\documentclass[preprint,12pt]{elsarticle}
\usepackage[margin=2.5cm]{geometry}
\usepackage[T1]{fontenc}
\usepackage{amsmath,amssymb,amsfonts}
\usepackage{bm}
\usepackage{graphicx}
\usepackage{booktabs}
\usepackage{siunitx}
\usepackage{xcolor}
\usepackage{placeins}
\usepackage{hyperref}
\usepackage[nameinlink,noabbrev]{cleveref}
\biboptions{numbers,sort&compress}
\journal{Physics Letters B}

\newcommand{\dd}{\mathrm{d}}
\newcommand{\Tc}{T_c}
\newcommand{\RAA}{R_{AA}}
\newcommand{\Stot}{\Delta S_{\rm tot}}

\begin{document}

\begin{frontmatter}
\title{Non-Gaussian Momentum Transfers in Heavy-Quark Langevin Dynamics: A Metropolis–Hastings Approach}
\author[aff1]{Nowo Riveli}
\ead{nowo@unpad.ac.id}

\affiliation[aff1]{
  organization={Departmen Fisika, FMIPA, Universitas Padjadjaran},
  city={Sumedang},
  postcode={45363},
  country={Indonesia}
}

\begin{abstract}
Relativistic Langevin dynamics of heavy quarks in the quark–gluon plasma assume
Gaussian momentum transfers, although the microscopic transfer law is
non-Gaussian. We incorporate jumps with asymmetric exponential tails into the
Langevin update and apply a Metropolis–Hastings correction so the dynamics
stays in detailed balance with the J\"uttner distribution, reducing the
Gaussian noise to keep the second moment fixed. For charm, the acceptance
falls from $0.97$ at $v=0.1$ to $0.09$ at $v=0.98$ and the realized transfer
is nearly Gaussian despite the kernel's tails. In a static medium the
correction preserves the J\"uttner moments, while uncorrected jumps heat the
system. In a Bjorken background it reduces the charm heat by $1.15\%$  with
$\Delta R_{AA} \leq 0.014$, rising to $27\%$  in a controlled mass scaling at
$M=24$~GeV, which we do not interpret as a bottom-quark prediction.
\end{abstract}


\end{frontmatter}

\section{Introduction}

Heavy quarks are produced early in the heavy-ion collision primarily via hard scattering, and then interact with the QGP via momentum exchange. At low and intermediate momentum the momentum exchange is generally treated as Brownian motion via a relativistic Langevin equation with a drag term and Gaussian diffusion \cite{r1,r2,r3}. The drag and diffusion coefficients are tied by a fluctuation--dissipation relation such that in the long-time limit the system evolves to the J\"uttner distribution; if the relation is incorrect then the long time limit is a different distribution \cite{r4,r5}.

There are two distinct approximations in a Langevin treatment. The first is to replace many of the small transfers with local drift and diffusion. The justification for this replacement in terms of Boltzmann evolution is well understood \cite{r6,r7}. The second is that the treatment must specify what happens to the transfers outside the diffusive regime. Ke, Xu and Bass have already combined discrete perturbative scatterings with continuous Langevin evolution \cite{r8}. A similar approach is to separate the soft and hard contributions at the level of transport coefficients \cite{r9}. Our aim is different in that rather than assigning a microscopic cross section to each hard event, we constrain a jump law using the shape of a longitudinal probability distribution.

Results from different calculations are difficult to compare as they all have different transport dynamics and different medium background. Typical medium comparisons \cite{r10,r11} involve running different transport models in the same background to isolate the first of these. Other work \cite{r12,r13,r14} involves comparing against different expansion histories, different flow field and different initial fluctuations to see the of the second. To isolate the effect of dynamics we use the same temperature history and same initial sample across the variations of the algorithm considered in our simulations.

The first two moments need not be enough to determine equilibration. In holographic plasmas, the force correlators and Langevin are the quantities which describe the fluctuations about a moving probe \cite{r15,r16}. The full transfer law in strongly coupled $\mathcal N=4$ SYM theory also contains mixed longitudinal and transverse cumulants \cite{r17}. There is a universal constraint on the kernel which relates gain to loss without the need for the Gaussian Einstein relation to hold on the first two microscopic moments \cite{r18}. In the weakly coupled gauge theory Du Plessis and Scheihing-Hitschfeld obtained asymmetric exponential tails beyond leading logarithmic order \cite{r19}. Their result does not imply that the microscopic dynamics needs a Metropolis correction.

For steep spectra the choice of reference dynamics is especially important. A comparison at fixed drag in strongly coupled SYM shows enhanced survival at high momentum \cite{r20}. At very weak coupling much of the survival can in fact be accounted for by drag alone \cite{r21}. A difference in heat between two dynamics cannot be attributed exclusively to cumulants of order three and higher unless the drag is the same in both. Here the comparison is at fixed second moments rather than fixed drag.

We propose a velocity dependent jump law and apply the Metropolis--Hastings rule \cite{r22,r23} to the off-diagonal transition rates of this law, then subtract the accepted jump contribution from the Gaussian variance budget. This is necessary because for a finite mass quark a large transfer will change both the energy and the direction used to define the next proposal, so that hoding a frozen velocity distribution does not establish detailed balance between the two ends of a jump. We test this by evolving the same initial sample with Gaussian noise alone, with the uncorrected jump proposal, and with the corrected jumps.

The contributions of this paper are (i) A reversible jump channel coupled to a diffusion with a common J\"uttner stationary density in continuous time, (ii) a two parameter fit to a normalised QCD curve with a common strength parameter across velocities, (iii) a paired (common random number) comparison of Langevin dynamics with and without jumps which resolves percent level effects and (iv) a statement of when the effect is important: mass, velocity and tail acceptance.

We use a parametrization of the initial charm spectrum from Ref.~\cite{r24} rather than its fractional time evolution. The difference is physical: our increments can be non-Gaussian even though the model remains Markovian. We study collisional transport at the quark level. Calculations which include hydrodynamic flow \cite{r25}, radiative loss
\cite{r26}, hadronization and hadronic interactions \cite{r27} will address additional sources of spectral modification that are not included in this work.

The outline of this paper is as follows: Section~\ref{sec:model} defines the momentum update, the longitudinal kernel and the algorithm. Section~\ref{sec:validation} validates the jump channel: the rate function of the simulated update, the acceptance, and the J\"uttner stationarity in a static medium. Section~\ref{sec:results} presents the results in a Bjorken-expanding medium, including the parameter sensitivity and mass dependence. Section~\ref{sec:conclusions} contains the conclusions and limitations.

\section{Model}
\label{sec:model}
\subsection{Momentum update}
\label{sec:update}
The heavy quark momentum is advanced in time steps $\Delta t$ in the local rest frame of the medium. Each step ia a combination of a Gaussian (Langevin) increment and a non-Gaussian kick,
\begin{equation}
	\Delta\mathbf p=\Delta\mathbf p_{\rm L}+\delta\mathbf p_{\rm J},
	\label{eq:update}
\end{equation}
with the It\^o form
\begin{align}
	\Delta\mathbf p_{\rm L}&=\mathbf A\,\Delta t+\sqrt{\kappa_{G,L}\Delta t}\;\xi_L\,\hat{\mathbf p}
	+\sqrt{\kappa_{G,T}\Delta t}\,\bigl(\xi_1\hat{\mathbf e}_1+\xi_2\hat{\mathbf e}_2\bigr),\label{eq:langevin}\\
	\mathbf A&=-\frac{\kappa_{G,L}\,\mathbf p}{2TE}+(\kappa_{G,L}-\kappa_{G,T})\frac{\mathbf p}{p^2}
	+s_{\kappa'}\,\frac12\frac{\dd\kappa_{G,L}}{\dd p}\,\hat{\mathbf p},
	\label{eq:drift}\\
	\delta\mathbf p_{\rm J}&=\chi\,\mathbf k .\label{eq:kick}
\end{align}
Here $\xi_L,\xi_{1,2}$ are independent standard normals; $\hat{\mathbf e}_{1,2}$ span the plane transverse to $\hat{\mathbf p}$; $\mathbf k$ is a proposed kick; and $\chi=1$ with probability $\lambda\Delta t\,a$ and $\chi=0$ otherwise; with $\lambda$ the jump rate and $a$ the acceptance probability. The Gaussian noise strengths $\kappa_{G,L}$ and $\kappa_{G,T}$ are reduced relative to the Langevin values $\kappa_L$ and $\kappa_T$ so that the kicks don't contribute the the second moment, and $s_{\kappa'}\in\{0,1\}$ switches the last term of the drift on or off. Pure Langevin dynamics is the case without kicks and with $\kappa_{G,L}=\kappa_L$, $\kappa_{G,T}=\kappa_T$.

\subsection{Longitudinal kernel}
\label{sec:kernel}
The kicks are drawn from the longitudinal momentum-transfer kernel of Ref.~\cite{r19}. In this subsection we use units $T=1$ and $\kappa_L=1$. The kernel $K(x)$ is read as the cumulant generating-function per unit time for the longitudinal momentum transfer $\Delta p_L$ of a quark with velocity $v$,
\begin{equation}
	K(x)=\lim_{\Delta t\to0}\frac{1}{\Delta t}\,\ln\bigl\langle e^{\,x\,\Delta p_\parallel}\bigr\rangle ,
\end{equation} 
where $\Delta p_\parallel$ is the longitudinal momentum transfer in a time $\Delta t$; the sign of $x$ is fixed by this definition. It is the sum of a Gaussian part and a jump part,
\begin{equation}
	K(x)=\underbrace{-\frac{vx}{2}+\frac{x^2}{2}}_{K_G(x)}
	+\underbrace{\rho\left[\frac{p_fR_f}{R_f-x}+\frac{p_bR_b}{R_b+x}-1\right]}_{K_J(x)} .
	\label{eq:kernel}
\end{equation}
The Gaussian part has the drag $-v/2$ and unit variance. The jump part is the L\'evy generating function of a compound Poisson process \cite{rx1} with rate $\rho$ and jumps of density
\begin{equation}
	q(k)=p_fR_fe^{-R_fk}\Theta(k)+p_bR_be^{R_bk}\Theta(-k),
	\label{eq:qk}
\end{equation}
i.e.\ steep forward kicks on the gain side with parameter $R_f=R_b+v$ and soft backward kicks on the loss side with parameter $R_b=c_R/[2(2\gamma^2-1)]$, where $p_f=R_b/(R_f+R_b)$ and $p_b=1-p_f$ make the density continuous at $k=0$. The first two moments follow from Eq.~\eqref{eq:kernel},
\begin{equation}
	M_1=K'(0)=-\frac v2+\rho\Bigl(\frac{p_f}{R_f}-\frac{p_b}{R_b}\Bigr),\qquad
	M_2=K''(0)=1+\rho\,m_2^u,\quad m_2^u=\frac{2p_f}{R_f^2}+\frac{2p_b}{R_b^2},
\end{equation}
and the jump share of the second moment is
\begin{equation}
	f(v)=\frac{\rho\,m_2^u}{1+\rho\,m_2^u}.
	\label{eq:fjump}
\end{equation}
In the simulation the kernel is normalised to the total second moment $\kappa_L$; the Gaussian share is then $1-f$ and the jump rate in physical units is
\begin{equation}
	\lambda=\frac{f\,\kappa_L}{m_2^u\,T^2}.
	\label{eq:lambda}
\end{equation}
The $R_b$, $R_f$, $p_f$, $f$ and $\lambda$ are all evaluated at the velocity of the quark from which the kick is being proposed.

The kernel is written in units $T=\kappa_L=1$ so that $R_f$ and $R_b$ are dimensionless and are in units of $k_L/T$. In the simulation the momenta are in GeV and times in fm$/c$: $\kappa_L=4\pi T^3/(2\pi T D_s)/\hbar c$ is in GeV$^2$/fm, so $\lambda$ in Eq.~\eqref{eq:lambda} is in fm$^{-1}$ and the kick density is $q(k_L)=T^{-1}\hat q(k_L/T)$ with the dimensionless $\hat q$ of Eq.~\eqref{eq:qk}.

\paragraph{Rate function.}
For a momentum transfer per unit time $c=K'(x)$ the large-deviation (rate) function is the Legendre transform $I(c)=xc-K(x)$. In the variables
\begin{equation}
	X=\frac{c}{M_1},\qquad Y=-\frac{M_2}{M_1^2}\bigl(xc-K\bigr),
	\label{eq:XY}
\end{equation}
which are invariant under an overall rescaling of $K$ (so the normalised simulated kernel can be compared with the analytic one), the Gaussian part alone gives $c=-v/2+x$, $X=1-2x/v$, $xc-K_G=x^2/2$ and hence
\begin{equation}
	Y=-\tfrac12(1-X)^2 .
\end{equation}
For all velocities considered here $M_1$ is less than zero (e.g.\ $M_1=-0.050,\,-0.251,\,-0.497$ at $v=0.1,\,0.5,\,0.95$), so the gain side (forward, steep) kicks are associated with $X<0$ and the loss-side (soft) kicks to $X>0$.
The poles of $K_J$ at $x=R_f$ and $x=-R_b$ replace the quadratic dependence by linear tails: as $x$ tends to $R_f^-$ ($X\to-\infty$) we have $Y\simeq-(M_2R_f/|M_1|)\,|X|$ and as $x$ tends to $-R_b^+$ ($X\to+\infty$) we have $Y\simeq-(M_2R_b/|M_1|)\,X$.

\begin{figure}\centering
	\includegraphics[width=0.62\textwidth]{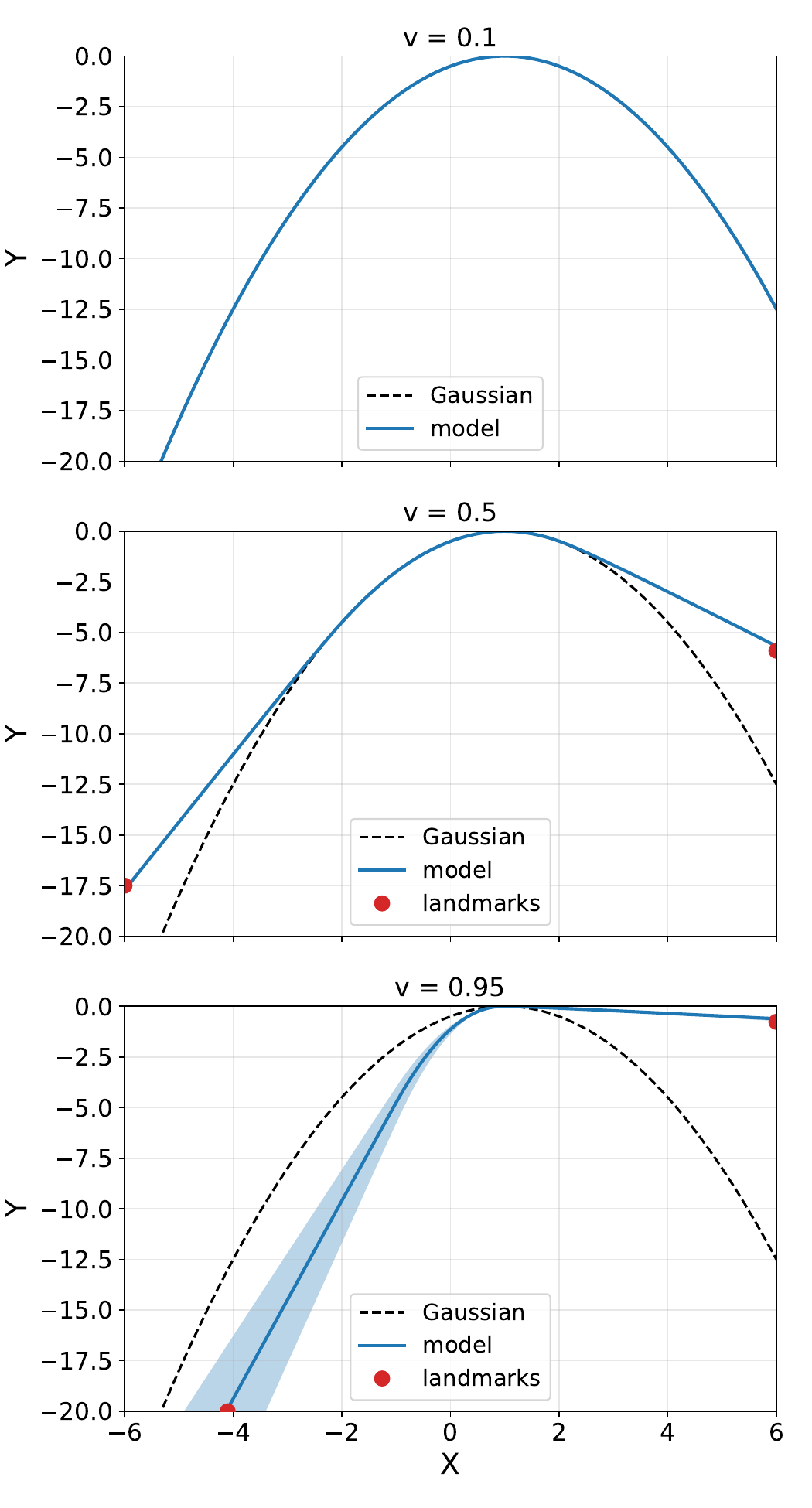}
	\caption{Rate function $Y(X)$ at $v=0.1,\,0.5,\,0.95$: Gaussian (dashed), calibrated kernel (solid), and the band $\rho/1.4\le\rho\le1.4\rho$ (shaded); the circles are the landmarks read from the $g=0.1$ curve of Ref.~\cite{r19}. The band is not visible at $v=0.1$ and $0.5$, where the kernel is independent of $\rho$ within that range.}
	\label{fig:kernel}
\end{figure}

\paragraph{Calibration.}
The parameter $c_R$ sets the scale of the soft-loss side tail via $R_b$ and $\rho$ controls the jump strength and hence $f$. We calibrate these to the weak coupling ($g=0.1$) curve of Fig.~1 of Ref.~\cite{r19} using only the landmark values read at the axis crossings at $v=0.5$ and $v=0.95$ (no digitised curve is available): at $v=0.5$, $Y=-5.9$ at $X=+6$ and $Y=-17.5$ at $X=-6$; at $v=0.95$, $Y=-0.77$ at $X=+6$ and $Y=-20$ at $X=-4.1$. A single pair $c_R=1.17$, $\rho=6.9\times10^{-4}$ is used at all velocities and reproduces the data (Fig.~\ref{fig:kernel}): at $v=0.5$ it gives $Y=-5.68$ and $Y=-17.72$ and at $v=0.95$ it gives $Y=-0.62$ at $X=+6$ and $X=-4.13$ at $Y=-20$. At $v=0.1$ the model predicts $Y(X=+6)=-12.48$. The uncertainty of the calibration is represented by a band $\rho/1.4\le\rho\le1.4\,\rho$. In Fig.~\ref{fig:kernel} the band is not visible at $v=0.1$ and $v=0.5$ (it is narrower than $0.012$ and $0.11$ in $Y$ respectively) but is visible only at $v=0.95$.

\subsection{Jump algorithm}
\label{sec:algorithm}

\paragraph{Jump.}
At each step a kick is proposed with probability $\lambda\Delta t$ (Eq.~\eqref{eq:lambda}; the largest value of $\lambda\Delta t$ is of order $10^{-4}$). A proposed kick has a longitudinal component $k_L$ along $\hat{\mathbf p}$ as given by Eq.~\eqref{eq:qk}, and a transverse magnitude $k_T$ with an exponential density $R_be^{-R_bk_T}$ and an isotropic
azimuth so that the proposed density in momentum space is
\begin{equation}
	q(\mathbf k\,|\,\mathbf p)=q(k_L)\,\frac{R_be^{-R_bk_T}}{2\pi k_T}
\end{equation}
(momenta in units of $T$). 

We compare three dynamics.
\begin{itemize}
	\item \textbf{Reference dynamics.} Pure Langevin dynamics (as defined in Sec.~\ref{sec:update}) is the reference point against which all other dynamics are compared.
	\item \textbf{Jump + MH.} A proposed kick $\mathbf p\to\mathbf p'=\mathbf p+\mathbf k$ is accepted with Metropolis--Hastings probability
	\begin{equation}
		a=\min\left\{1,\;e^{-(E'-E)/T}\,\frac{\lambda(\mathbf p')}{\lambda(\mathbf p)}\,
		\frac{q(\mathbf p-\mathbf p'\,|\,\mathbf p')}{q(\mathbf p'-\mathbf p\,|\,\mathbf p)}\right\}.
		\label{eq:mh}
	\end{equation}
	The reverse proposal is evaluated at the new momentum: its longitudinal axis is $\hat{\mathbf p}'$ and $R_b$, $R_f$, $p_f$ and $\lambda$ are all evaluated at the velocity of $\mathbf p'$. The longitudinal and transverse components of $-\mathbf k$ are thus different from those of $\mathbf k$. The jump chain is therefore in detailed balance with respect to $P_{\rm eq}\propto e^{-E/T}$: the ratio $r(\mathbf p\to\mathbf p')$ in the minimum is such that $r(\mathbf p\to\mathbf p')\,r(\mathbf p'\to\mathbf p)=1$ (we check this numerically, the largest residual of $\ln r+\ln r_{\rm rev}$ being of order $10^{-13}$). The Gaussian part itself is stationary (see the $\kappa'$ term below) so the full dynamics is stationary with respect to $P_{\rm eq}$ in continuous time and is effectively so for a finite step.
	\item \textbf{Jump (no MH).} All proposals are accepted ($a=1$). This variant is used only to show what the MH step does: the jumps contribute to the second moment without any drag compensation and the quark heats up.
\end{itemize}

The three dynamics use common random numbers (the Gaussian noise, the proposals and the acceptance test are all drawn from three separate generators for each quark at every step) so the differences between the dynamics are matched. The reduced Gaussian amplitude is different from the Langevin one, so even trajectories which have no accepted are not the same.

\paragraph{Reduced second moment.}
Pure Langevin dynamics has Gaussian noise strengths $\kappa_L$ (longitudinal) and $\kappa_T$ (transverse) given by the transport coefficient $2\pi TD_s$ (Sec.~\ref{sec:bjorken}). The accepted kicks carry second moment $\lambda\langle a\,k_L^2\rangle$ longitudinally and $\lambda\langle a\,k_{T,i}^2\rangle$ in each transverse direction, all averaged over the proposal density. To maintain the total second moment equal to that of pure Langevin dynamics we reduce the Gaussian part,
\begin{equation}
	\kappa_{G,L}=\kappa_L\,(1-F_L),\qquad \kappa_{G,T}=\kappa_T-\kappa_L\,G_T ,
	\label{eq:matching}
\end{equation}
with $\kappa_LF_L=\lambda\langle a\,k_L^2\rangle$ and $\kappa_LG_T=\lambda\langle a\,k_{T,i}^2\rangle$. Using
$\langle k_L^2\rangle=m_2^u$ and $\langle k_{T,i}^2\rangle=1/R_b^2$ these are
\begin{equation}
	F_L=f\,s_L,\qquad G_T=f\,g\,s_T,\qquad g=\frac{1}{R_b^2\,m_2^u},
\end{equation}
where $s_L=\langle a\,k_L^2\rangle/\langle k_L^2\rangle$ and $s_T=\langle a\,k_T^2\rangle/\langle k_T^2\rangle$ are the surviving fractions (i.e.\ the fraction of the jump second moment which survives the acceptance step). Rejected jumps therefore return their share of the second moment to the Gaussian part.

As $a$ depends on $M$, $T$ and $p$, we compute $s_L$, $s_T$ and the mean acceptance before each run on a grid of seven temperatures (0.16--0.46~GeV) and 45 momenta ($p/M=0.02$--$10$), with $2\times10^5$ proposals per point and smooth $F_L$ and $G_T$ in $\ln p$; the run interpolates the table bilinearly in $(T,\ln p)$. 

\begin{figure}\centering
	\includegraphics[width=0.62\textwidth]{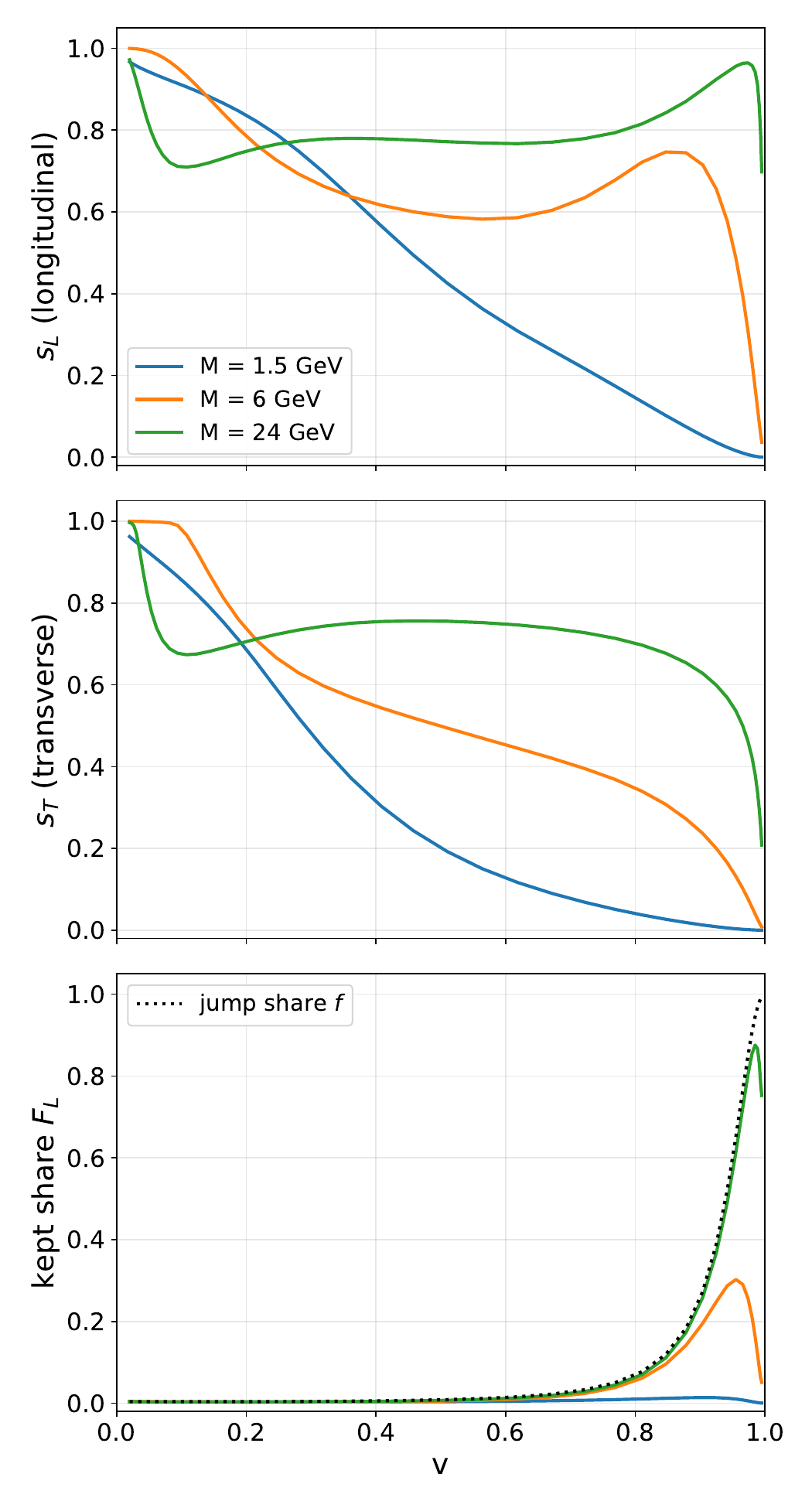}
	\caption{Surviving fraction of the jump second moment, longitudinal (top) and transverse (middle), and jump share $f$ ()dotted) with the kept share $F_L$ (bottom), at $T=0.31$~GeV.}
	\label{fig:surv}
\end{figure}

Table~\ref{tab:surv} and Fig.~\ref{fig:surv} show the table at the grid temperature $T=0.31$~GeV. For charm the kept fraction is at most $F_L\simeq0.011$ because most of the jumps at high velocity are rejected, whereas for $M=24$~GeV it reaches $0.56$ at $v=0.95$ and $0.85$ at $v=0.98$. If $\kappa_{G,T}$ were to become negative we would set it to zero (this never occurs in our runs). The largest $G_T$ over all tables used in the Bjorken and static simulations is $0.19$ (static test, $M=24$~GeV, $\rho\times30$), below $\kappa_T/\kappa_L=0.75$; the largest $F_L$ is $0.85$.

Only the second moments are matched. The first moment (the drag) is not: it differs from pure Langevin due to the jump kernel and the MH acceptance. The changes in heat and entropy described below are therefore due to a higher-cumulant effect as well as this change in the effective drift.

\begin{table}\centering\small
	\caption{Matching table at a single temperature grid ($T=0.31$~GeV): jump share $f$, surviving fractions $s_L$, $s_T$ (raw), kept shares $F_L$, 	$G_T$ (smoothed in $\ln p$, so $F_L\neq f\,s_L$ where $s_L$ varies rapidly with $p$) and mean acceptance.}
	\label{tab:surv}
	\begin{tabular}{rrrrrrrr}
		\toprule
		$M$ [GeV] & $v$ & $f$ & $s_L$ & $s_T$ & $F_L$ & $G_T$ & acceptance\\
		\midrule
		1.5 & 0.10 & 0.0037 & 0.9104 & 0.8565 & 0.0033 & 0.0018 & 0.9705\\
		1.5 & 0.50 & 0.0085 & 0.4386 & 0.2020 & 0.0038 & 0.0011 & 0.6200\\
		1.5 & 0.80 & 0.0699 & 0.1460 & 0.0410 & 0.0100 & 0.0016 & 0.4197\\
		1.5 & 0.95 & 0.5969 & 0.0194 & 0.0045 & 0.0111 & 0.0013 & 0.1814\\
		1.5 & 0.98 & 0.9069 & 0.0040 & 0.0009 & 0.0039 & 0.0004 & 0.0889\\
		\midrule
		6.0 & 0.10 & 0.0037 & 0.9437 & 0.9795 & 0.0034 & 0.0020 & 0.9057\\
		6.0 & 0.50 & 0.0085 & 0.5904 & 0.4991 & 0.0053 & 0.0029 & 0.8020\\
		6.0 & 0.80 & 0.0699 & 0.7101 & 0.3474 & 0.0553 & 0.0143 & 0.7650\\
		6.0 & 0.95 & 0.5969 & 0.5249 & 0.1457 & 0.2960 & 0.0424 & 0.6610\\
		6.0 & 0.98 & 0.9069 & 0.2330 & 0.0562 & 0.2114 & 0.0261 & 0.4972\\
		\midrule
		24.0 & 0.10 & 0.0037 & 0.7105 & 0.6757 & 0.0026 & 0.0014 & 0.8562\\
		24.0 & 0.50 & 0.0085 & 0.7723 & 0.7558 & 0.0069 & 0.0044 & 0.9285\\
		24.0 & 0.80 & 0.0699 & 0.8095 & 0.7016 & 0.0634 & 0.0299 & 0.9222\\
		24.0 & 0.95 & 0.5969 & 0.9502 & 0.5499 & 0.5625 & 0.1646 & 0.8907\\
		24.0 & 0.98 & 0.9069 & 0.9581 & 0.4231 & 0.8540 & 0.1906 & 0.8472\\
		\bottomrule
	\end{tabular}
\end{table}

\paragraph{The $\kappa'$ term.}
The final term in Eq.~\eqref{eq:drift}, $\kappa'\equiv\dd\kappa_{G,L}/\dd p$, is the It\^o (noise-induced drift) correction. It appears because $\kappa_{G,L}=\kappa_L[1-F_L(p)]$ depends on the momentum through $F_L$.In the simulation the $\kappa'$ term can be switched on or off ($s_{\kappa'}$). Its effect is tested in a static medium in Sec.~\ref{sec:static}.

\FloatBarrier
\section{Validation}
\label{sec:validation}

\subsection{Rate function from the simulation and acceptance}
\label{sec:ratefn}
We first test whether the simulated update reproduces the analytic rate function of Sec.~\ref{sec:kernel}. At a fixed velocity we estimate the rate function of the longitudinal transfer of one step of the algorithm: the Gaussian part and its Einstein drag are taken from the matching table and the jump part is sampled via exponential tilting, which allows us to reach the tails. The geometric $O(1/p)$ It\^o terms are not part of the kernel and are excluded. 

\begin{figure}\centering
	\includegraphics[width=0.62\textwidth]{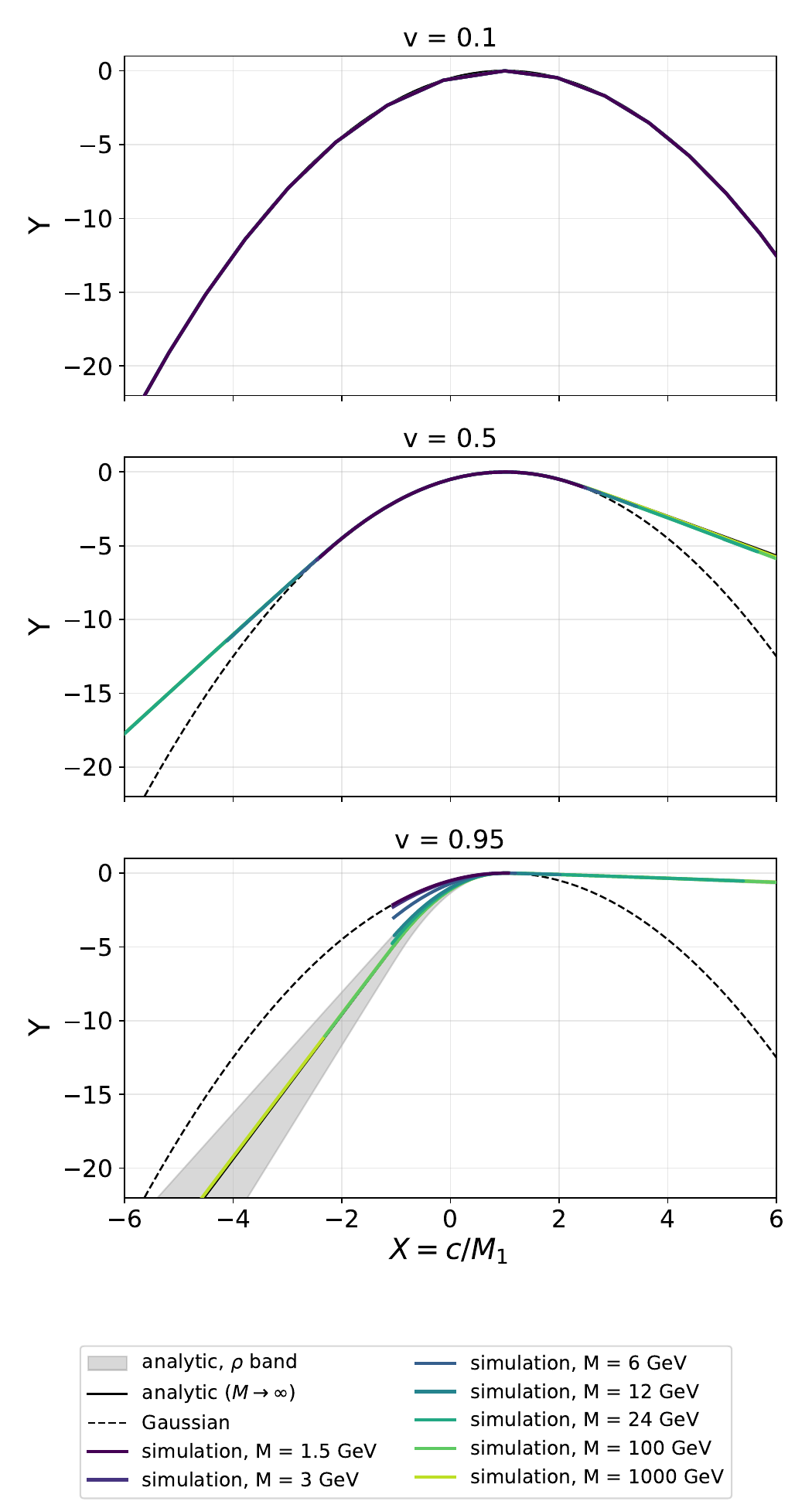}
	\caption{Rate function from the simulated update for several masses at $v=0.1$, $0.5$ and $0.95$, compared to the analytic curve and the Gaussian. At $v=0.95$ the curves for $M\le24$~GeV cut off at $X\simeq-1.05$ which is the domain limit of the estimator.}
	\label{fig:ratesim}
\end{figure}

\begin{figure}\centering
	\includegraphics[width=0.62\textwidth]{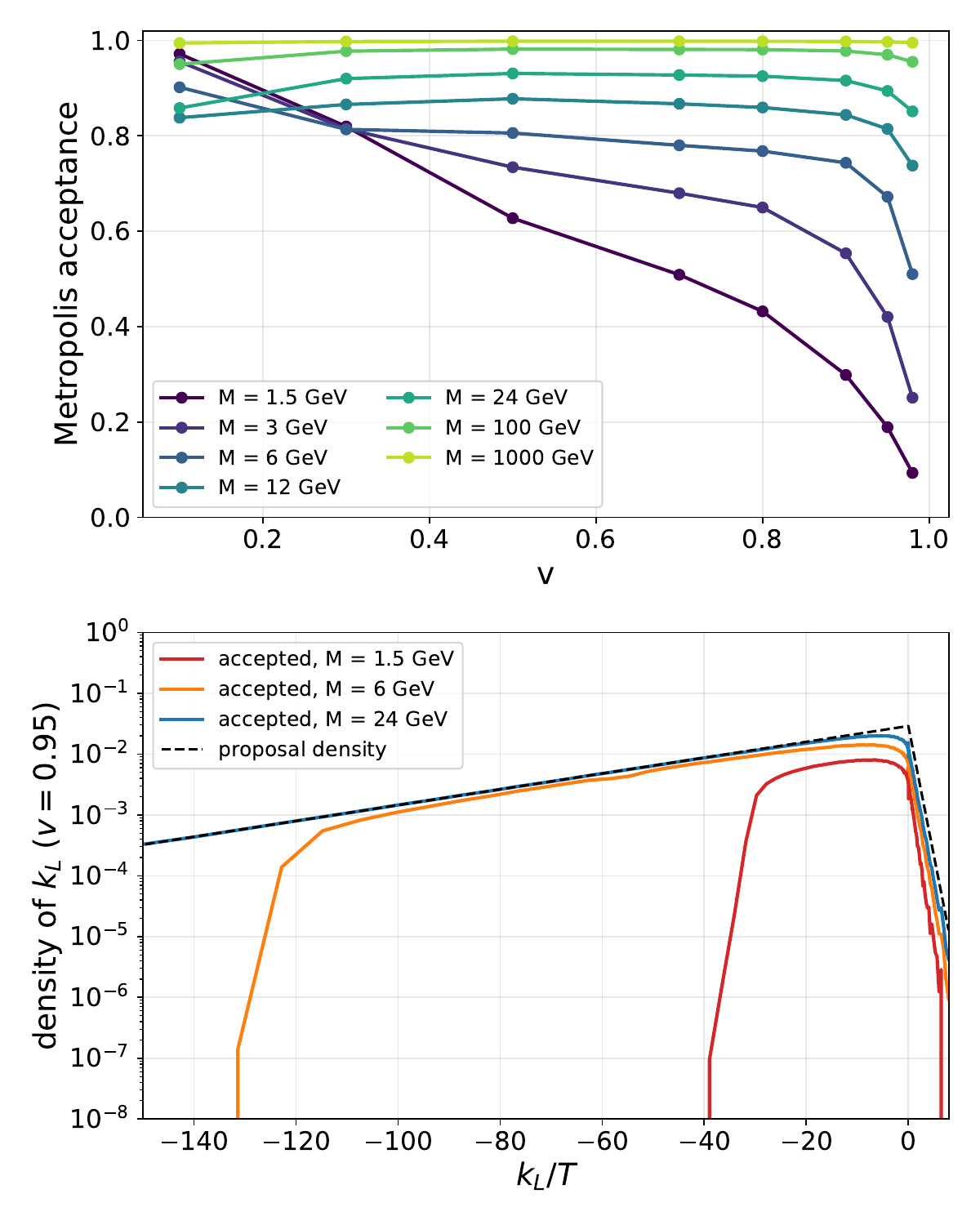}
	\caption{Mean acceptance of the MH step vs velocity (top) and distribution of the accepted loss side kicks (bottom). The accepted soft tail is cut at $k_L\simeq-2p$.}
	\label{fig:acc}
\end{figure}

The estimator requires $x<R_f$ so the curves cut off at $X\simeq-1.05$ at $v=0.95$ for $M\le24$~GeV; this is an estimator domain limit rather than a statistical or physical one. Figure~\ref{fig:ratesim} shows the results for $M=1.5$--$1000$~GeV compared to the analytic curve. At $v=0.1$ all the masses agree with the analytic curve which is essentially Gaussian. At $v=0.95$ the charm curve tracks the Gaussian one and the non-Gaussian forward tail only appears  for $M\gtrsim100$~GeV: for $M=100$ and $1000$~GeV the curves follow the analytic one down to $Y\simeq-22$ (largest deviation $0.07$--$0.24$ for 	$|X|<6.5$). This supports reading the kernel of Ref.~\cite{r19} as the $M\to\infty$ limit. This is illustrated in the acceptance (Fig.~\ref{fig:acc}). 

The mean acceptance falls with the velocity for small masses: for charm it drops from $0.97$ at $v=0.1$ to $0.09$ at $v=0.98$, while it stays close to one for $M=1000$~GeV. The accepted loss side kicks are cut at $k_L\simeq-2p$ ($2p\simeq30\,T$ for charm and $\simeq120\,T$ for 	$M=6$~GeV): beyond this point the reversed move would take the quark backward with more energy and the MH step would reject it. This is why for charm most of the non-Gaussian tail is rejected at high velocity.

\subsection{Static medium: J\"uttner stationarity}
\label{sec:static}
\begin{figure}\centering
	\includegraphics[width=\textwidth]{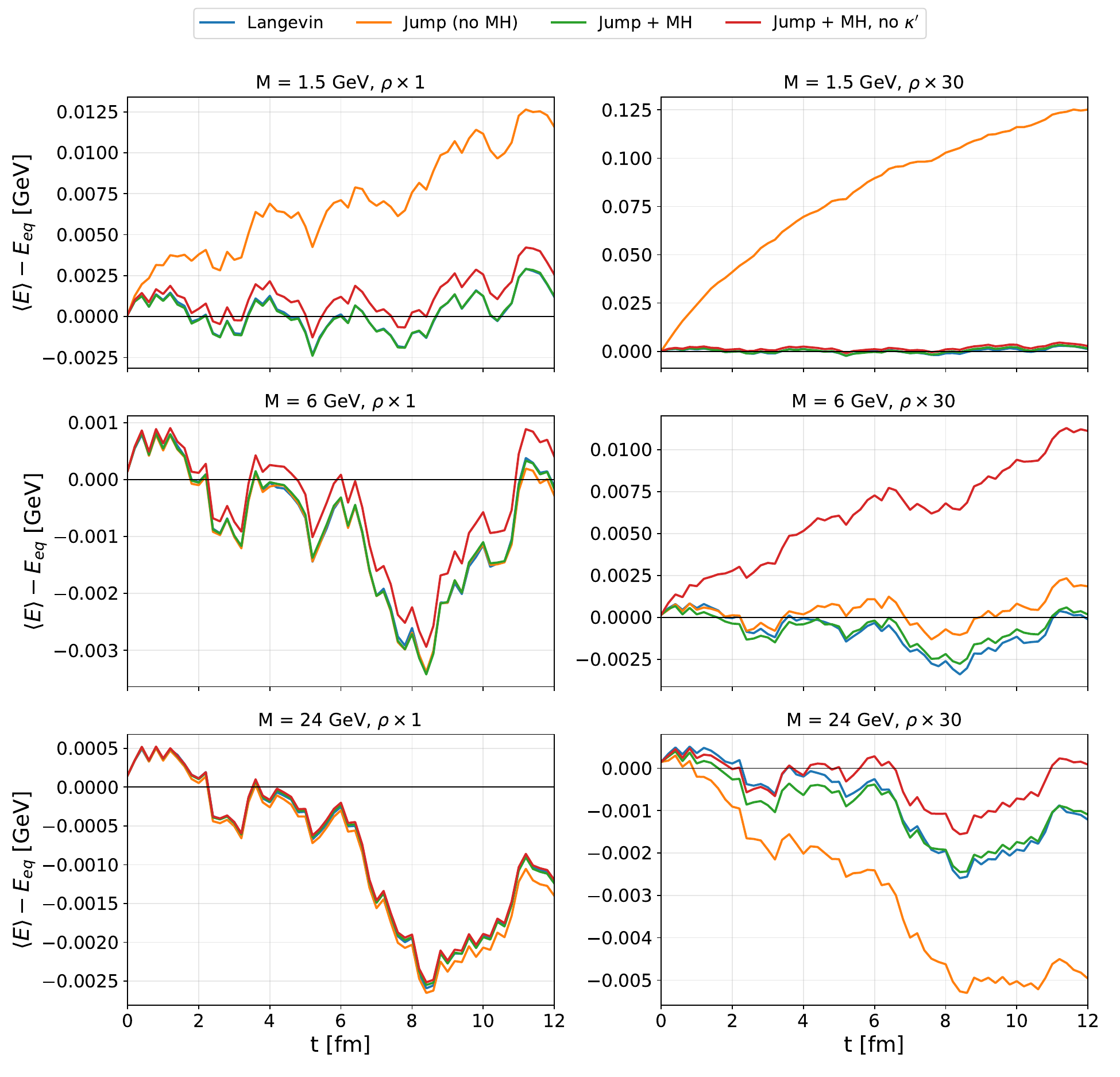}
	\caption{Static test, $\langle E\rangle-E_{\rm eq}$ versus time. Rows: $M=1.5$, $6$, $24$~GeV; columns: $\rho\times1$ (left) and $\rho\times30$ (right).}
	\label{fig:staticE}
\end{figure}

\begin{figure}\centering
	\includegraphics[width=\textwidth]{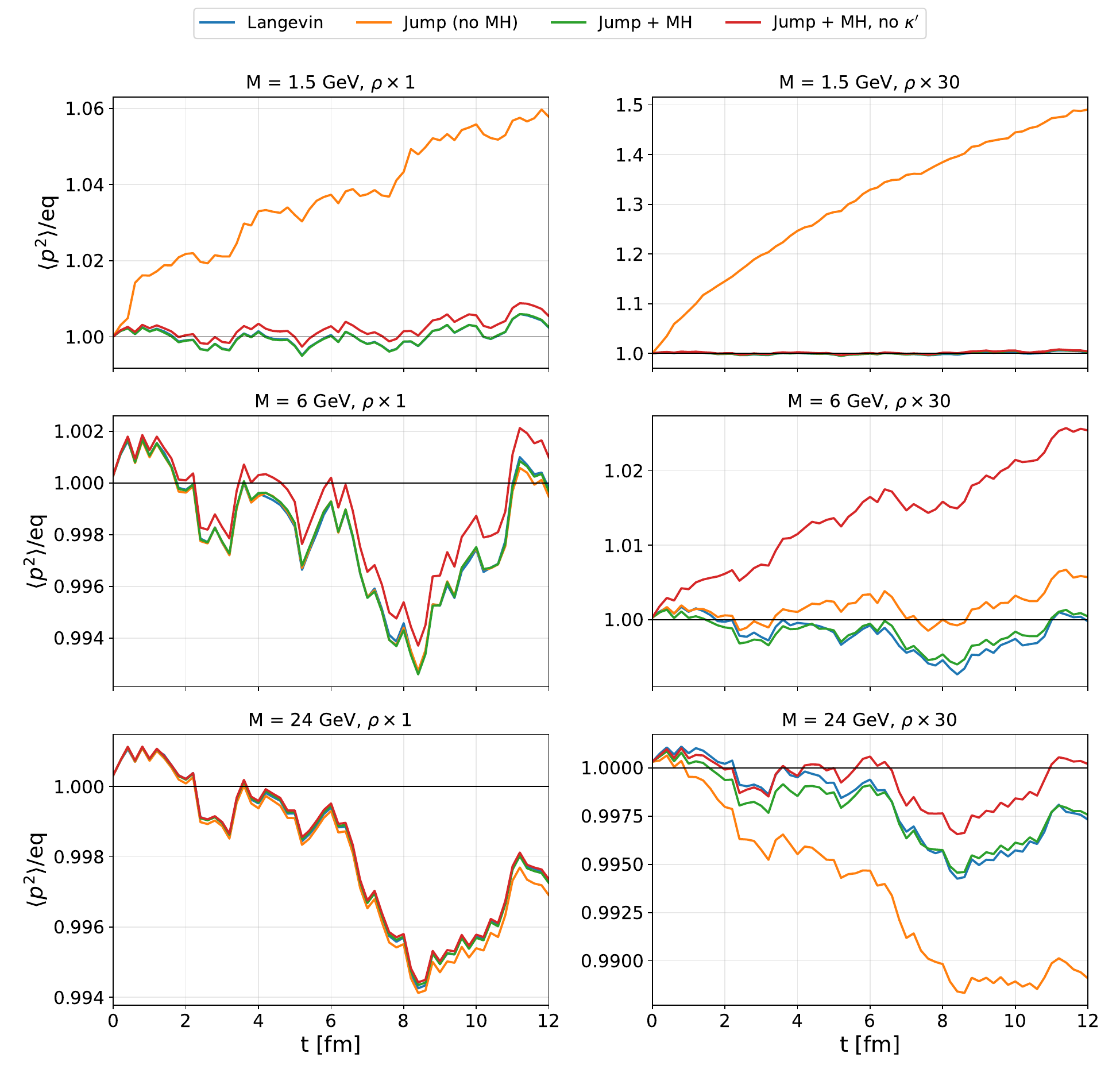}
	\caption{Static test, $\langle p^2\rangle/{\rm eq}$; same layout as Fig.~\ref{fig:staticE}.}
	\label{fig:staticp2}
\end{figure}

\begin{figure}\centering
	\includegraphics[width=\textwidth]{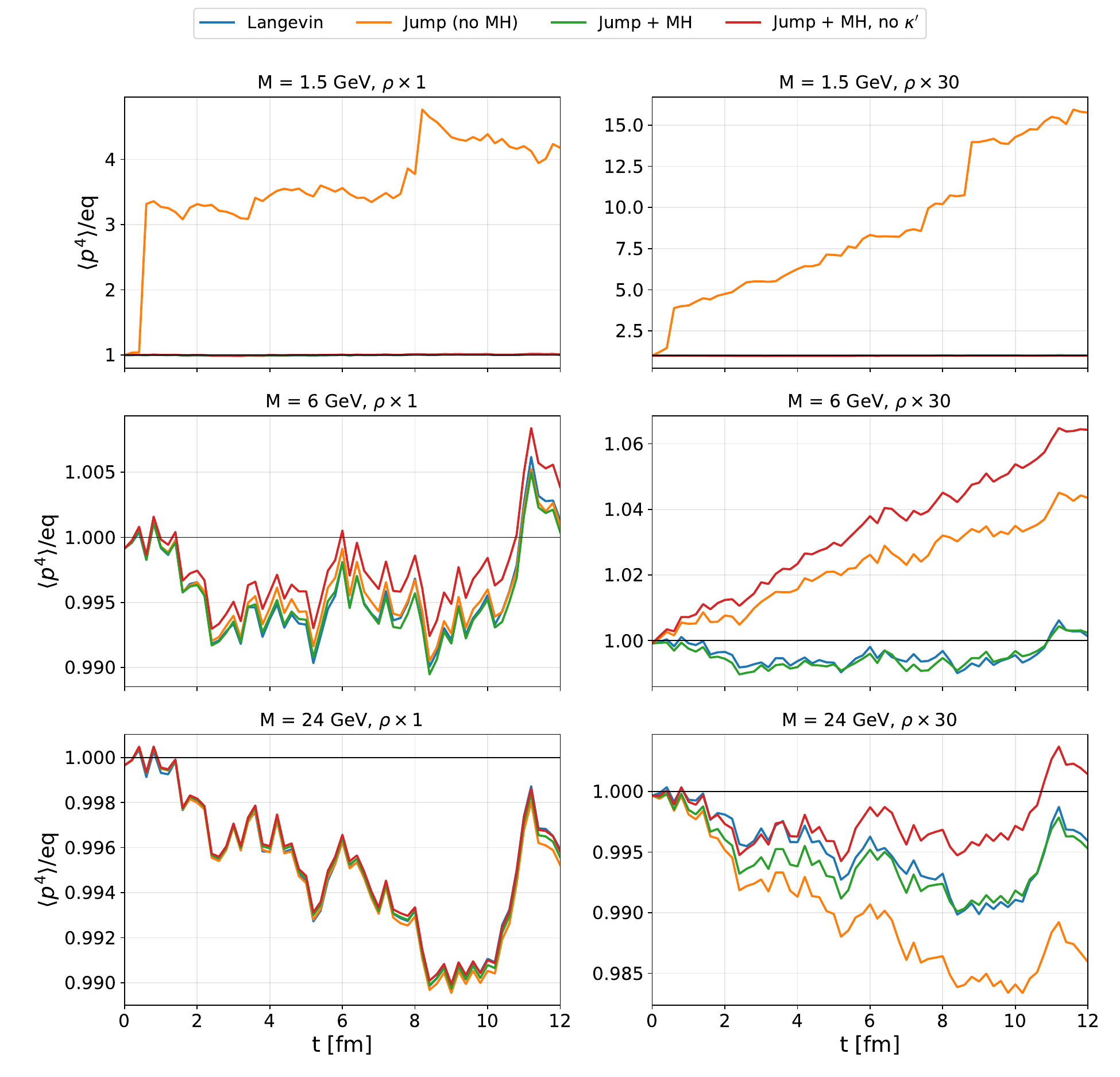}
	\caption{Static test, $\langle p^4\rangle/{\rm eq}$; same layout as Fig.~\ref{fig:staticE}.}
	\label{fig:staticp4}
\end{figure}

We evolve quarks at $T=0.3$~GeV for 12~fm from the J\"uttner distribution and monitor
$\langle E\rangle-E_{\rm eq}$, $\langle p^2\rangle/{\rm eq}$ and $\langle p^4\rangle/{\rm eq}$
(Table~\ref{tab:static}, Figs.~\ref{fig:staticE}--\ref{fig:staticp4}). $\langle E\rangle$ and
$\langle p^2\rangle$ are the main quantities of ineterest; $\langle p^4\rangle$ is dominated by rare large kicks and is included only for illustration.

\begin{table}[htbp]
	\centering
	\caption{Static medium test at fixed $T=0.3$~GeV (Jüttner stationarity). Deviations of the mean energy and of $\langle p^2\rangle$ from their equilibrium values after $t=12$~fm/$c$; the number in parentheses is the statistical error in the last digits.}
	\label{tab:static}  
	\begin{tabular}{llcc}
		\toprule
		Case & Dynamics & $\langle E\rangle-E_{\rm eq}$ (GeV) & $\langle p^2\rangle/\langle p^2\rangle_{\rm eq}$ \\
		\midrule
		Langevin
		& $M=1.5$~GeV  & $0.0012(18)$  & $1.0024(40)$ \\
		& $M=6$~GeV    & $-0.0001(16)$ & $0.9998(35)$ \\
		& $M=24$~GeV   & $-0.0012(15)$ & $0.9973(34)$ \\
		\midrule
		$M=1.5$, $\rho\times1$
		& no MH        & $0.0116(21)$  & $1.058(11)$ \\
		& MH           & $0.0012(18)$  & $1.0025(40)$ \\
		& MH, no $\kappa'$ & $0.0026(18)$ & $1.0054(40)$ \\
		\midrule
		$M=1.5$, $\rho\times30$
		& no MH        & $0.1251(34)$  & $1.491(22)$ \\
		& MH           & $0.0015(18)$  & $1.0032(40)$ \\
		& MH, no $\kappa'$ & $0.0028(17)$ & $1.0043(40)$ \\
		\midrule
		$M=6$, $\rho\times30$
		& no MH        & $0.0019(16)$  & $1.0057(37)$ \\
		& MH           & $0.0002(16)$  & $1.0005(35)$ \\
		& MH, no $\kappa'$ & $0.0111(16)$ & $1.0254(37)$ \\
		\midrule
		$M=24$, $\rho\times30$
		& no MH        & $-0.0050(15)$ & $0.9891(34)$ \\
		& MH           & $-0.0011(15)$ & $0.9976(34)$ \\
		& MH, no $\kappa'$ & $0.0001(15)$ & $1.0002(34)$ \\
		\bottomrule
	\end{tabular}
\end{table}

For charm at the nominal $\rho$ the Langevin and the Jump + MH dynamics remain at the J\"uttner values whereas the no-MH dynamics heats up ($\langle E\rangle-E_{\rm eq}=+0.0116\pm0.0021$~GeV, $\langle p^2\rangle/{\rm eq}=1.058\pm0.011$);
$\langle p^4\rangle/{\rm eq}$ of the no-MH dynamics increases in steps when a rare large kick occurs (Fig.~\ref{fig:staticp4}). Multiplying $\rho$ by $30$ makes the effect large: $+0.125\pm0.003$~GeV and $\langle p^2\rangle/{\rm eq}=1.49\pm0.02$
without MH, while MH stays at equilibrium. For $M=6$ and $24$~GeV all dynamics coincide at the nominal $\rho$, because the velocities reached at $T=0.3$~GeV are small and jumps are rare; this test therefore passes trivially. 

At $\rho\times30$ and $M=6$~GeV the no-MH dynamics changes only slightly ($\langle p^2\rangle/{\rm eq}=1.006\pm0.004$) as the acceptance at the thermal velocity of
$M=6$~GeV is about $0.8$ (against about $0.5$ for charm, Fig.~\ref{fig:acc}) and the MH step rejects very few proposals; MH stays at equilibrium ($1.0005\pm0.0035$). At $\rho\times30$ and $M=24$~GeV the no-MH run is slightly below the others ($\langle p^2\rangle/{\rm eq}=0.989\pm0.003$ against $0.998\pm0.003$ with MH), a difference of about $1.8\sigma$ with unpaired errors in both $\langle p^2\rangle$ and $\langle E\rangle$. We do not claim to have an explanation. 

Switching off the $\kappa'$ term has no significant effect for charm: $\langle p^2\rangle/{\rm eq}=1.0054\pm0.0040$ at $\rho\times1$ and $1.0043\pm0.0040$ at $\rho\times30$, versus $1.0025\pm0.0040$ and $1.0032\pm0.0040$ with the term. At $M=24$~GeV and $\rho\times30$ the two agree within errors ($1.0002\pm0.0034$ without the term, $0.9976\pm0.0034$ with it; unpaired difference is $0.5\sigma$). At $M=6$~GeV and $\rho\times30$ where $F_L$ varies most rapidly with $p$ (Table~\ref{tab:surv}) the removal of the term causes heating of the ensemble: $\langle E\rangle-E_{\rm eq}=+0.0111\pm0.0016$~GeV, $\langle p^2\rangle/{\rm eq}=1.0254\pm0.0037$ and $\langle p^4\rangle/{\rm eq}=1.064\pm0.009$, versus $+0.0002\pm0.0016$~GeV, $1.0005\pm0.0035$ and $1.002\pm0.008$ with the term. We keep the term in all production runs for consistency with the construction, not because we think it is necessary. The data at the production parameters require it: it is the It\^o drift which on its own makes the Gaussian part stationary in the case where $\kappa_{G,L}$ depends on $p$ and is only statistically required in that one regime.


\FloatBarrier
\section{Results in a Bjorken-expanding QGP}
\label{sec:results}

\subsection{Setup and observables}
\label{sec:bjorken}
The medium is a Bjorken-cooling background \cite{rx2}, $T(\tau)=T_0(\tau_0/\tau)^{1/3}$ with $T_0=0.45$~GeV, $\tau_0=0.6$~fm and $\Tc=0.17$~GeV, ending at $\tau\simeq11.2$~fm. The quark is propagated in its local rest frame with no transverse expansion or hydrodynamic flow. We take $\kappa_L = 2\pi TD_s=5$ as the reference value (Sec.~\ref{sec:kernel}), with $\kappa_T/\kappa_L=0.75$; these are model inputs. The initial charm spectrum is $(x_1+p_T)^{-x_2}$ with $x_1=9.0$ and $x_2=10.28$, fitted to FONLL as given in Eq.~(16) of Ref.~\cite{r24}; FONLL itself is described in Ref.~\cite{r62}. The longitudinal momentum $p_z$ is drawn from a Gaussian of width $\sigma_z=0.8$~GeV. We use $\Delta t=0.02$~fm and $N=2\times10^5$ quarks per dynamics.

We compute the number-normalised $\RAA$ (the final count per $p_T$ bin divided by the initial count), the heat $Q=-(E_f-E_i)$ and the total entropy production $\Stot=\ln P_0-\ln P_t+\Delta S_{\rm med}$ \cite{r45,r46}. Since $T$ changes during the evolution, the medium entropy is accumulated step by step,
\begin{equation}
	\Delta S_{\rm med} = -\sum_n \frac{E(p_{n+1})-E(p_n)}{T(\tau_n)}.
\end{equation}
$P_t$ is estimated from a two-dimensional histogram in $(p_T,p_z)$ with three-dimensional cell volumes and bilinear interpolation of $\ln P_t$; $P_0$ is the initial density. The integral fluctuation theorem $\langle e^{-\Stot}\rangle=1$ is used as a consistency check for charm only (Sec.~\ref{sec:charm}). The absolute value of $\langle\Stot\rangle$ is a function of $\sigma_z$ so we look at ratios: the $Q$ ratio and the $S$ ratio are the mean heat and the mean $\langle\Stot\rangle$ of a given dynamics divided by those of Langevin dynamics. All dynamics start from the same initial sample and use the same random numbers (Sec.~\ref{sec:algorithm}), so the ratios and $\Delta\RAA$ (a dynamics minus Langevin) are paired and their errors are the errors of the paired difference.

\subsection{Charm}
\label{sec:charm}
\begin{figure}[t]\centering
	\includegraphics[width=0.62\textwidth]{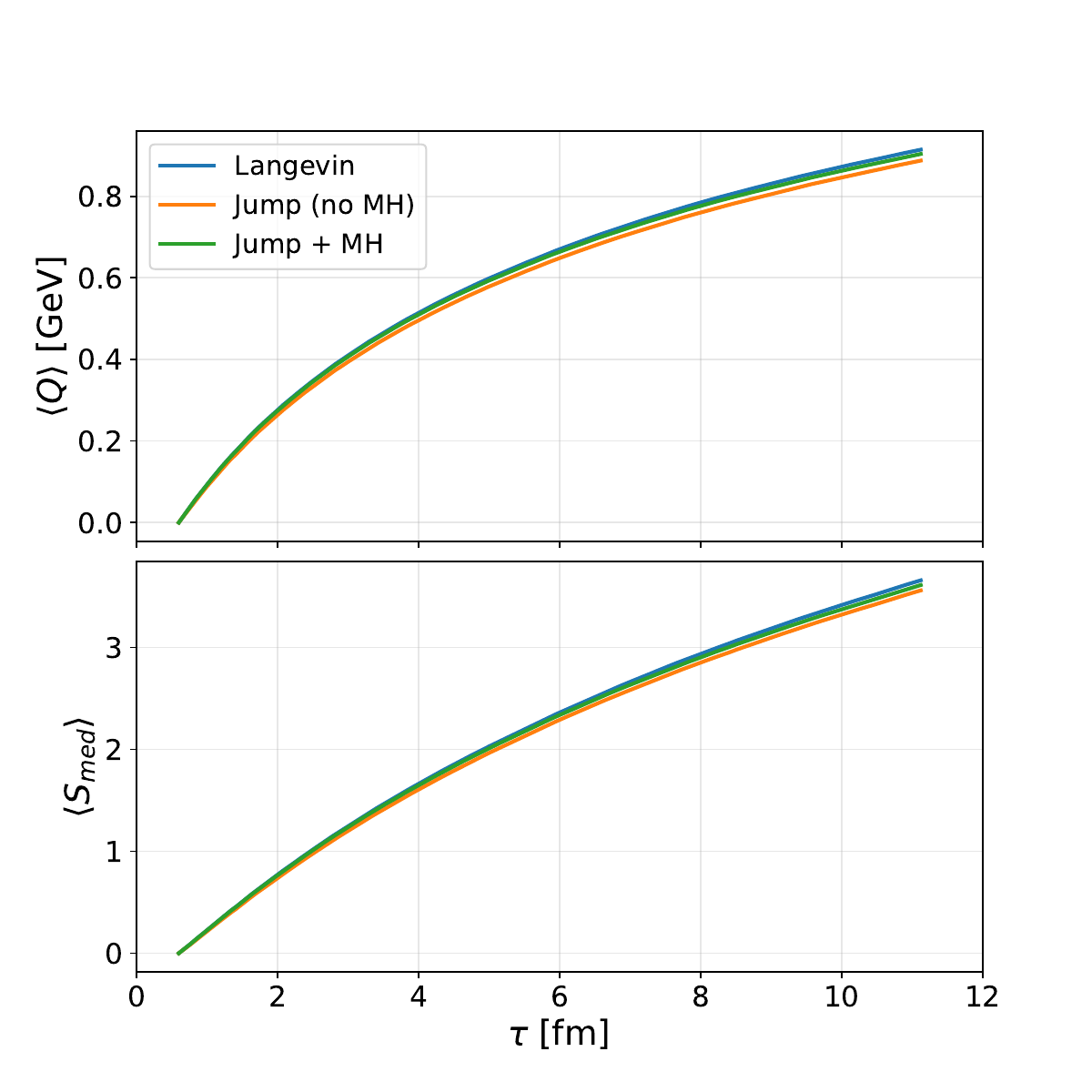}
	\caption{Mean heat $\langle Q\rangle$ (top) and mean medium entropy $\langle S_{\rm med}\rangle$ (bottom) versus $\tau$
		for the three dynamics.}
	\label{fig:heat}
\end{figure}

Table~\ref{tab:bjorken} gives the three dynamics. For the MH case we have a $1.15\%$ reduction in heat and a $1.0\%$ reduction in $\langle\Stot\rangle$. Without MH we have a $2.9\%$ reduction in heat (the drag is not equal to the extra diffusion) and $\langle\Stot\rangle$ does not indicate  failure for this case ($S$ ratio is $1.003$) although the fluctuation theorem does. Since only the second moment is matched, the $1.15\%$ reduction cannot be due to the non-Gaussian shape alone: it combines the change in the effective drag, due to the jump kernel and the acceptance, with the change in the shape of the momentum-transfer distribution, and we have not separated the two. The curves in Fig.~\ref{fig:heat} differ by at most about $3\%$ and are virtually indistinguishable so the jumps are a small correction to the accumulated heat.

\begin{table}\centering
	\caption{Charm in a Bjorken medium. The $Q$ and $S$ ratios are as defined in Sec.~\ref{sec:bjorken}; errors are from the paired difference.}
	\label{tab:bjorken}
	\begin{tabular}{lrrrrr}
		\toprule
		dynamics & $\langle Q\rangle$ [GeV] & $\langle\Stot\rangle$ & $\langle e^{-\Stot}\rangle$ & $Q$ ratio & $S$ ratio\\
		\midrule
		Langevin & 0.9142 & 2.253 & $1.035\pm0.047$ & 1 & 1\\
		Jump (no MH) & 0.8874 & 2.259 & $\gg1$ ($\sim10^{115}$) & $0.9707\pm0.0012$ & $1.003\pm0.001$\\
		Jump + MH & 0.9037 & 2.230 & $1.024\pm0.040$ & $0.9885\pm0.0001$ & $0.9897\pm0.0001$\\
		\bottomrule
	\end{tabular}
\end{table}

The integral fluctuation theorem, $\langle e^{-\Delta S_{\rm tot}}\rangle=1$ for the entropy associated with the heat only holds if the dynamics satisfy local detailed balance with respect to the J\"uttner distribution, such that $-\Delta E/T$ is equal to the log ratio of the forward and backward transition rates. Pure Langevin dynamics and Langevin dynamics with a non-constant diffusion coefficient both satisfy this condition. 

\begin{figure}[t]\centering
	\includegraphics[width=0.8\textwidth]{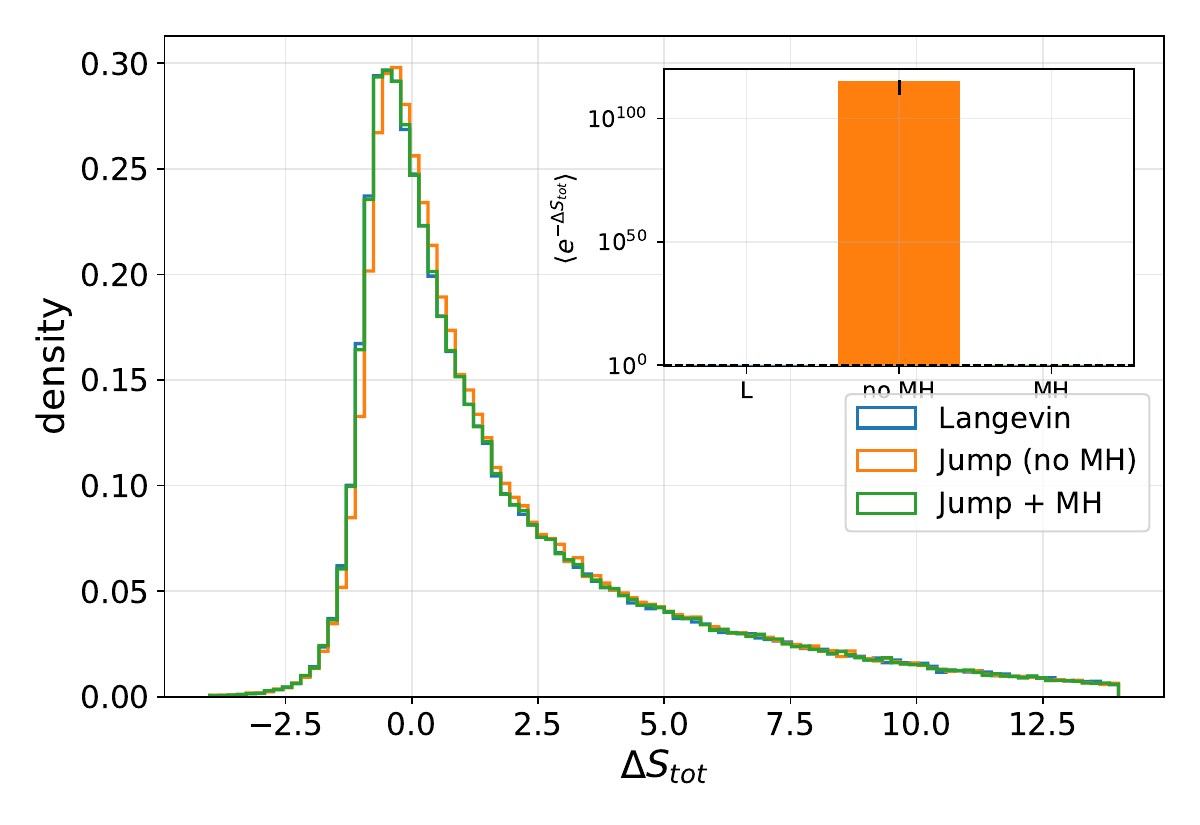}
	\caption{Distribution of $\Stot$ for the three dynamics. Inset: $\langle e^{-\Stot}\rangle$ (log scale); the dashed line is the expected value 1.}
	\label{fig:ift}
\end{figure}

The MH jumps do this and we get $1.035\pm0.047$ and $1.024\pm0.040$ (Fig.~\ref{fig:ift}) with $\langle\Delta S_{\rm tot}\rangle=2.25$ and $2.23$. Without MH the system is not stationary: heat$/T$ is no longer the log ratio of forward and backward rates and the estimator is dominated by a single rare trajectory (of order $10^{115}$). This shows that the heat estimator fails for the uncorrected jumps. It does not show that the fluctuation theorem is violated for these dynamics: with the full path-probability ratio, including the jump rates, the theorem holds for any Markov dynamics. The estimator of $\langle e^{-\Delta S_{\rm tot}}\rangle$ is very sensitive to rare trajectories; for charm the effective sample size is $N_{\rm eff}=481$ for Langevin and $N_{\rm eff}=656$ for Langevin plus MH, of $2\times10^5$. For $M\ge3$~GeV it is only 3--5 and we therefore report the theorem for charm only.

\begin{figure}\centering
	\includegraphics[width=0.62\textwidth]{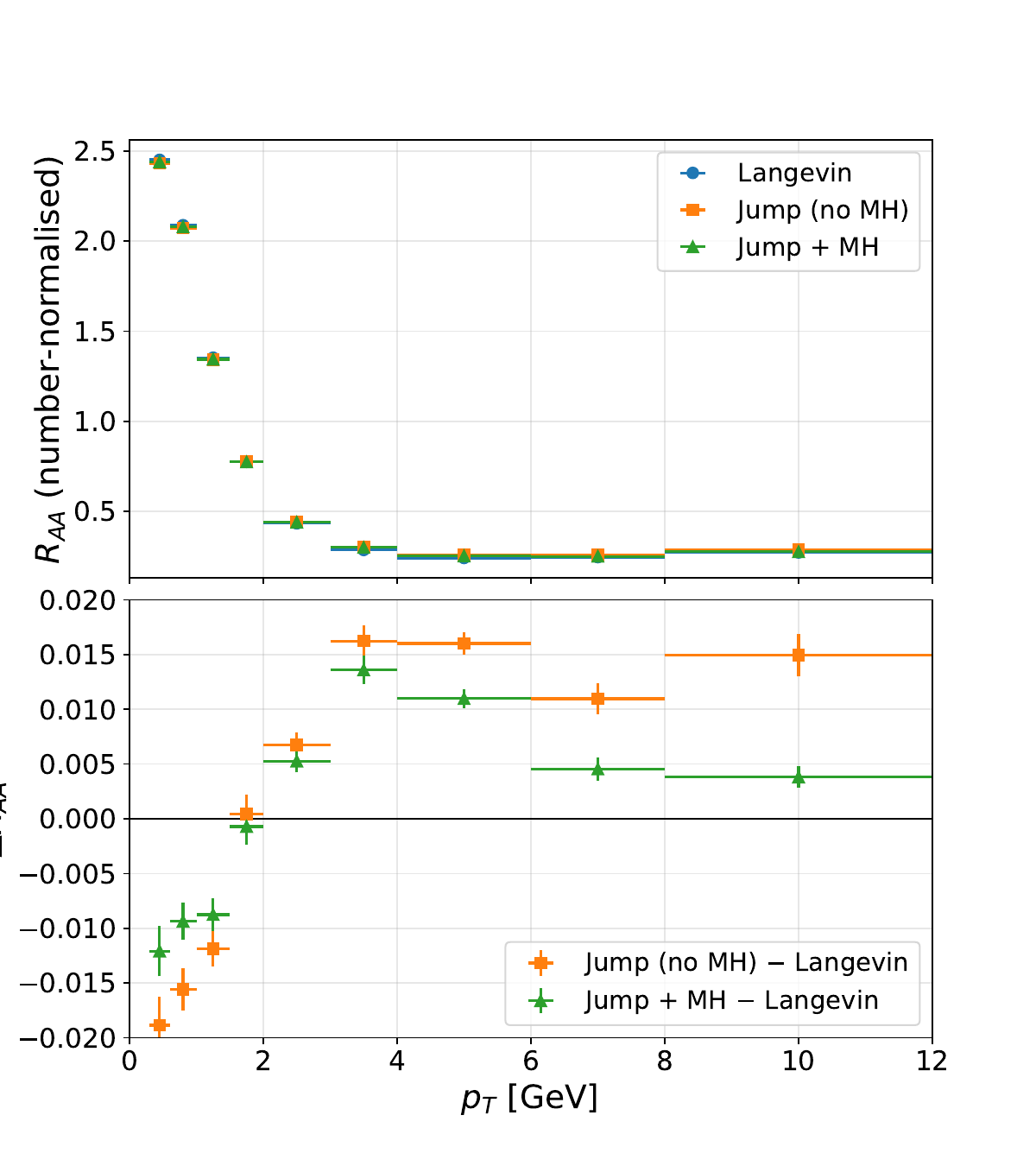}
	\caption{Number-normalised $\RAA$ (top) and $\Delta\RAA$ relative to Langevin (bottom).}
	\label{fig:raa}
\end{figure}

The effect on $\RAA$ is small (Fig.~\ref{fig:raa}). The Langevin $\RAA$ is greater than one at low $p_T$ due to quarks moving down from higher $p_T$ (number conservation) and is therefore not directly comparable to the measured $\RAA$; we report the paired difference $\Delta\RAA$. With MH, $\Delta\RAA=-0.012$ at $p_T\simeq0.45$~GeV, changes sign near 1.7~GeV, reaches $+0.0135$ at $3.5$~GeV and $+0.004$ at $10$~GeV, so $|\Delta\RAA|\le0.014$. Without MH the shift at high $p_T$ is larger ($+0.015$ at $8$--$12$~GeV). The jumps move quarks from low to high $p_T$ and the MH step reduces the high $p_T$ shift.

\subsection{Sensitivity}
\label{sec:sensitivity}
Table~\ref{tab:sens} shows how the Jump + MH results depend on $\rho$, $\Delta t$ and $2\pi TD_s$. ``Central'' is the reference set of parameters: $\rho=6.9\times10^{-4}$, $\Delta t=0.02$~fm, $2\pi TD_s=5$ and $N=2\times10^5$; each group varies one parameter and keeps the others at their central values.

For charm the heat reduction keeps its sign and stays between $0.7\%$ and $1.4\%$ over all the variants ($|\Delta\RAA|<0.02$ and the same sign pattern, negative below $\simeq1.7$~GeV and positive above). 
It is independent of the time step ($1.18\%$ at $\Delta t=0.01$~fm versus $1.15\%$ at $0.02$~fm, within two standard errors), increases with $2\pi TD_s$ (weaker coupling) and grows sub-linearly with the jump strength: roughly as $\rho^{0.65}$ for charm and $\rho^{0.4}$ at $M=24$~GeV, with the $\rho$ band gives $23.7\%$--$30.7\%$ (exponents from the three values of $\rho$). 

Changing $\rho$ by a factor 2 changes the charm effect by about 0.5 percentage points, whereas changing the mass from 1.5 to 24~GeV changes it by a factor 23.6 ($1.15\%\to27\%$). The mass is therefore the dominant control parameter via the MH acceptance, not the kernel normalisation or the numerical settings.

\begin{table}\centering\small
	\caption{Sensitivity of the heat and entropy ratios (Jump + MH over Langevin). The fluctuation theorem is not 	evaluated at $M=24$~GeV (Sec.~\ref{sec:charm}). The $\Delta t=0.01$ run uses $N=10^5$.}
	\label{tab:sens}
	\begin{tabular}{llrrr}
		\toprule
		& variation & $Q$ ratio & $S$ ratio & $\langle e^{-\Stot}\rangle$\\
		\midrule
		\multicolumn{5}{l}{\textit{$\rho$, $M=1.5$~GeV}}\\
		& $\rho/1.4=4.9\times10^{-4}$ & $0.9908\pm0.0001$ & $0.9915\pm0.0001$ & $1.034\pm0.046$\\
		& $\rho=6.9\times10^{-4}$ (central) & $0.9885\pm0.0001$ & $0.9897\pm0.0001$ & $1.024\pm0.040$\\
		& $1.4\rho=9.7\times10^{-4}$ & $0.9857\pm0.0001$ & $0.9876\pm0.0001$ & $1.024\pm0.040$\\
		\midrule
		\multicolumn{5}{l}{\textit{$\rho$, $M=24$~GeV}}\\
		& $\rho/1.4$ & $0.7634\pm0.0010$ & $0.7600\pm0.0010$ & --\\
		& $\rho$ (central) & $0.7291\pm0.0011$ & $0.7254\pm0.0011$ & --\\
		& $1.4\rho$ & $0.6930\pm0.0012$ & $0.6889\pm0.0012$ & --\\
		\midrule
		\multicolumn{5}{l}{\textit{$\Delta t$, $M=1.5$~GeV}}\\
		& $0.02$~fm (central) & $0.9885\pm0.0001$ & $0.9897\pm0.0001$ & $1.024\pm0.040$\\
		& $0.01$~fm & $0.9882\pm0.0001$ & $0.9896\pm0.0002$ & $1.10\pm0.14$\\
		\midrule
		\multicolumn{5}{l}{\textit{$2\pi TD_s$, $M=1.5$~GeV}}\\
		& $3$ & $0.9933\pm0.0001$ & $0.9967\pm0.0001$ & $0.997\pm0.026$\\
		& $5$ (central) & $0.9885\pm0.0001$ & $0.9897\pm0.0001$ & $1.024\pm0.040$\\
		& $7$ & $0.9860\pm0.0001$ & $0.9862\pm0.0001$ & $1.06\pm0.055$\\
		\bottomrule
	\end{tabular}
\end{table}

\subsection{Mass dependence}
\label{sec:mass}
\begin{figure}\centering
	\includegraphics[width=0.95\textwidth]{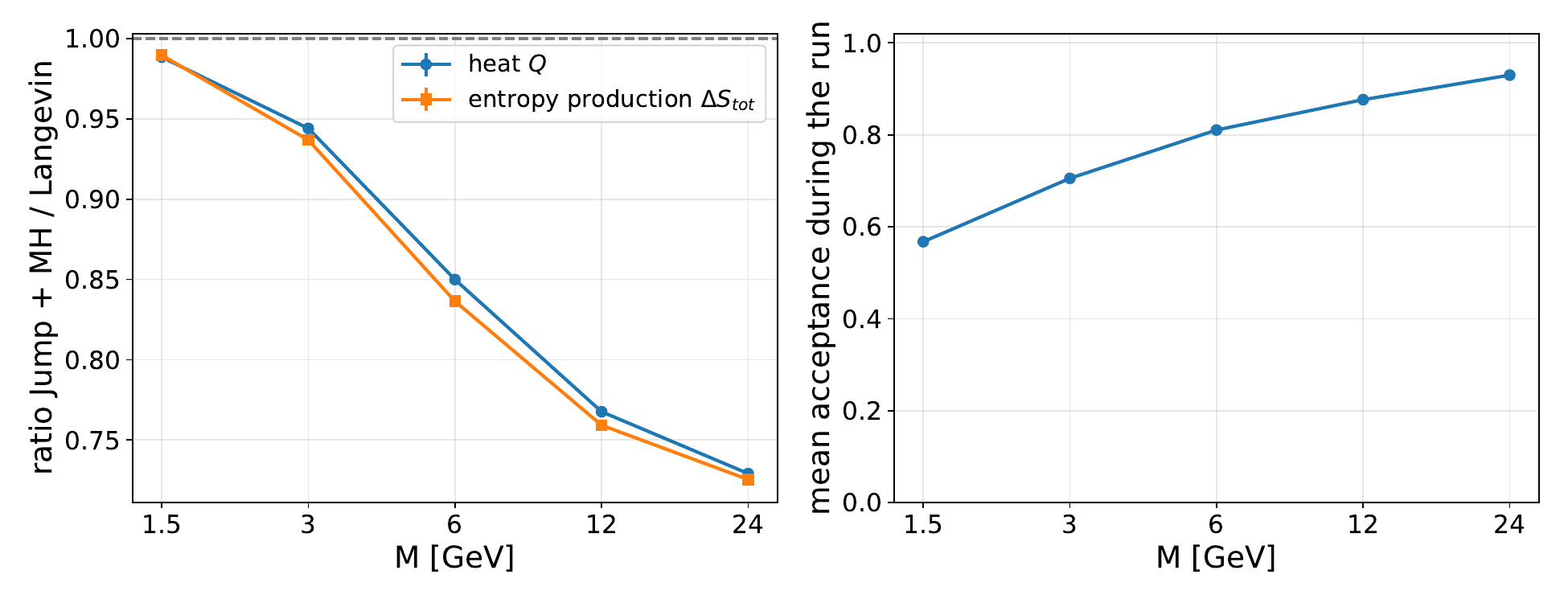}
	\caption{Mass scan: heat and entropy ratios (left) and mean acceptance (right).}
	\label{fig:mass}
\end{figure}

\begin{figure}\centering
	\includegraphics[width=\textwidth]{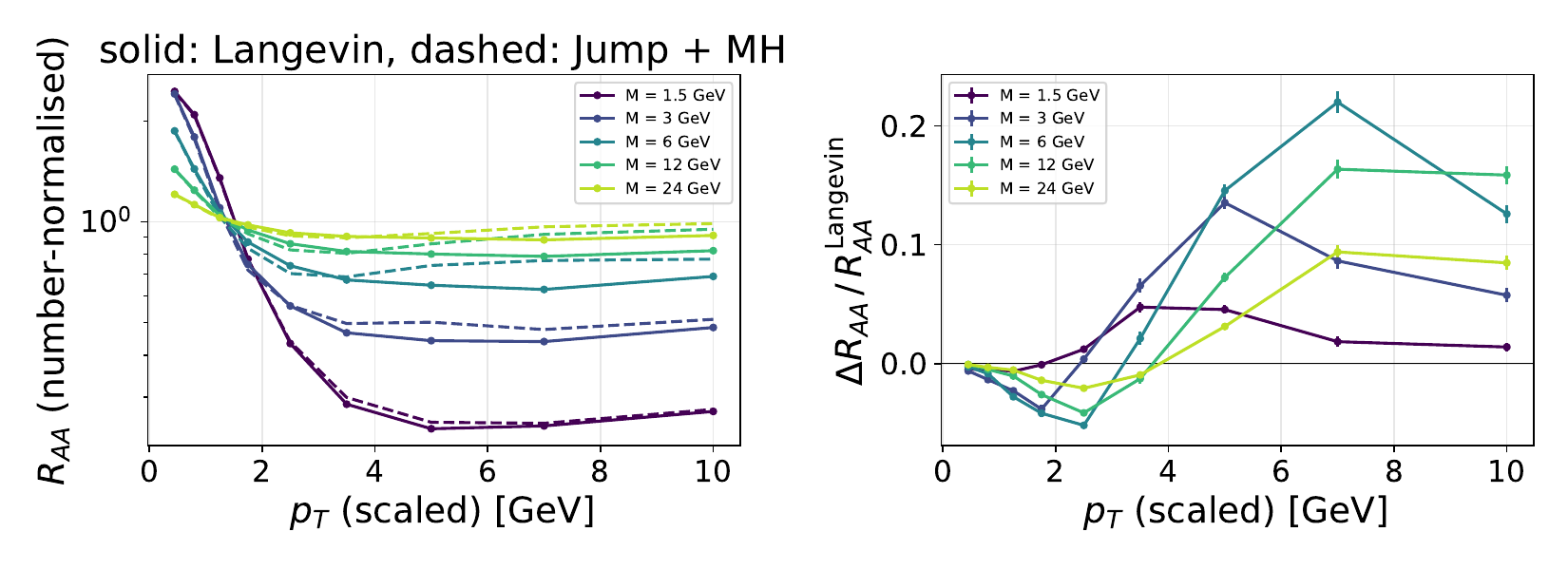}
	\caption{Absolute $\RAA$ for Langevin (solid) and Jump + MH (dashed) for several masses (left) and the jump effect relative to the Langevin $\RAA$ (right). Momenta are scaled by $M/1.5$~GeV.}
	\label{fig:raamass}
\end{figure}

To look at how the effect evolves with quark mass we scale the initial $p_T$ by $M/1.5$ so that all the masses start off with the same velocity distribution (Figs.~\ref{fig:mass} and \ref{fig:raamass}, Table~\ref{tab:mass}). This is a test of the kernel and not a model of bottom quarks. The heat ratio decreases monotonically from $0.989$ ($M=1.5$~GeV) to $0.729$ ($M=24$~GeV); the entropy ratio follows and the mean acceptance increases from $0.57$ to $0.93$. The fluctuation theorem cannot be tested for $M\ge3$~GeV (Sec.~\ref{sec:charm}); the heat and entropy ratios remain meaningful and are in agreement with each other.

The absolute $\RAA$ also varies with mass. At scaled $p_T\simeq7$~GeV (bin 6--8~GeV) the Langevin $\RAA$ goes from $0.25$ ($M=1.5$~GeV) to $0.88$ ($M=24$~GeV) as the heavier quarks relax more slowly for a given $\kappa$. The relative jump effect $\Delta\RAA/\RAA^{\rm Langevin}$ is therefore not monotonic in $M$: it peaks at $+22\%$ for $M=6$~GeV. It then decreases to $+9.4\%$ at $M=24$~GeV as the the Langevin baseline approaches unity for large $M$. The fraction of the suppression $1-\RAA$ which is recovered by the jumps, $(\RAA^{\rm J}-\RAA^{\rm L})/(1-\RAA^{\rm L})$, increases monotonically with $M$ from $0.006$ to $0.71$.

\begin{table}\centering\small
	\caption{Mass scan with scaled initial momentum. $\RAA^{\rm L}$ and $\RAA^{\rm J}$ are the Langevin and Jump + MH values in the scaled $p_T$ bin 6--8~GeV; ``recovered'' is $(\RAA^{\rm J}-\RAA^{\rm L})/(1-\RAA^{\rm L})$.}
	\label{tab:mass}
	\begin{tabular}{rrrrrrrr}
		\toprule
		$M$ [GeV] & $Q$ ratio & $S$ ratio & acceptance & $\RAA^{\rm L}$ & $\RAA^{\rm J}$ & rel.\ effect & recovered\\
		\midrule
		1.5 & $0.9885\pm0.0001$ & $0.9897\pm0.0001$ & 0.567 & 0.246 & 0.251 & $+0.018$ & 0.006\\
		3 & $0.9441\pm0.0002$ & $0.9369\pm0.0003$ & 0.705 & 0.439 & 0.477 & $+0.086$ & 0.068\\
		6 & $0.8500\pm0.0006$ & $0.8365\pm0.0007$ & 0.810 & 0.629 & 0.767 & $+0.220$ & 0.372\\
		12 & $0.7677\pm0.0009$ & $0.7592\pm0.0010$ & 0.877 & 0.789 & 0.918 & $+0.164$ & 0.611\\
		24 & $0.7291\pm0.0011$ & $0.7254\pm0.0011$ & 0.930 & 0.884 & 0.967 & $+0.094$ & 0.714\\
		\bottomrule
	\end{tabular}
\end{table}


\FloatBarrier

\section{Conclusions}
\label{sec:conclusions}
The central results is that a non-Gaussian proposal need not produce visibly non-Gaussian heavy quark dynamics.  For charm, finite mass kinematics and the Metropolis-Hastings correction strongly suppress the proposed tails: acceptance falss from $0.97$ at $v=0.1$ to $0.09$ at $v=0.98$, and the simulated rate function remains close to Gaussian. The equilibrium test clarifies why the correction matters: the MH dynamics preserve the J\"uttner moments within statistical errors, whilw accepting every jump produces a $6\%$ excess in  $\langle p^2\rangle$ at the calibrated strength and $49\%$ at thirty times that strength. Thus the proposal kernel's tails alone do not determine the realized transport; the equilibrium constraint and the quark's finite mass are decisive.

In the Bjorken-cooling calculation, the equilibrium-preserving jumps make a modest change for charm: heat dissipation falls by $1.15\%$, total entropy production by $1.0\%$, and $|\Delta R_{AA}|$ remains at or below $0.014$. These effects retain their sign and stay within $0.7\%-1.4\%$ under the parameter variations studied. The heat based entropy estimator is consistent with the integral fluctuation theorem for Langevin and MH-corrected dynamics; its failure without MH reflects the estimator's detailed-balance assumption, not a failure of the theorem for general Markov dynamics. Because we match the second moment rather than the drag, the heat change combines changes in effective drift and in the transfer distribution; this study does not separate those contribution.

Mass is a stronger control on the effect than the tested kernel and numerical parameters. In the controlled scan, where initial momentum scales with mass, acceptance rises from $0.57$ for charm to $0.93$ at $M = 24$~GeV, while the heat reduction grows from $1.15\%$ to $27\%$. The fraction of the $R_{AA}$ suppression recovered reaches $71\%$ at that mass, although the relative $R_{AA}$ change is non-monotonic because the Langevin baseline approaches unity. This scan isolates mass dependence within the model; it is not a prediction for bottom quarks.

\subsection{Limitations}
The study has clear limits. The medium is a Bjorken-cooling background without transverse expansion or flow, the quark is propagated in the local rest frame, and no data comparison is made. The transverse component of the kick is a phenomenological isotropic extension of the longitudinal kernel, not a result of the underlying calculation. At a finite time step, J\"uttner invariance is only approximate, and the $\kappa'$ term matters where the reduced noise strength varies quickly with momentum, as at $M=6$~GeV with thirty times the jump strength, but not for charm. The fluctuation theorem is tested for charm only, because for $M\ge3$~GeV the effective sample size of the exponential estimator is only 3--5 trajectories. Natural extensions are a full hydrodynamic background, a transverse kernel constrained by the same calculation, and a comparison with measured $R_{AA}$.

\bibliographystyle{elsarticle-num}
\bibliography{references}

\end{document}